\documentclass[5p,times,twocolumn]{elsarticle}
\usepackage[T1]{fontenc}
\usepackage[utf8]{inputenc}
\usepackage{amsmath,amssymb,bm,graphicx,array,booktabs}
\usepackage{capt-of}
\usepackage{stfloats}
\usepackage{cuted}
\usepackage[hidelinks]{hyperref}
\usepackage{xurl}
\usepackage{courier}
\biboptions{numbers,sort&compress}
\journal{Nano Materials Science}
\hypersetup{pdfauthor={Iftekher S. Chowdhury; Shah Haque; Eric Howard},pdfsubject={Research manuscript}}
\begin{document}
\raggedbottom
\begin{frontmatter}
\title{Sensing tuned polarizability of  mesoporous silica particles by optical trapping}

\author[a]{Iftekher S. Chowdhury}
\author[b]{Shah Haque}
\author[a,b]{Eric Howard\corref{cor1}}
\ead{eric.howard@mq.edu.au}
\cortext[cor1]{Corresponding author.}
\address[a]{School of Mathematical and Physical Sciences, Macquarie University, NSW 2109, Australia}
\address[b]{School of Computer Science, Southern Cross Institute, Sydney, Australia}
\begin{abstract}
\par\setlength{\parindent}{0pt}%
\noindent\textbf{Purpose:} To relate the optical trapping response of mesoporous silica particles to pore treatment, gold loading, and constituent polarizability.

\noindent\textbf{Methods:} Calcined, solvent-extracted, and gold-loaded particles were examined in an aqueous optical trap at 1064~nm. Lorentzian displacement spectra provided corner frequencies and Stokes-based stiffness estimates. A volume-conserving Maxwell--Garnett model was compared with Bruggeman and concentric-layer models using wavelength-dependent optical constants and hydrodynamic sensitivity calculations.

\noindent\textbf{Results:} Corner frequencies increased approximately linearly with laser power. Reported stiffness estimates were largest for gold-loaded particles followed by calcined and solvent-extracted particles. For an illustrative pore capacity of 0.35 the normalized real polarizability are 0.20994, 0.27682 and 0.54236 at gold volume fractions of zero, 0.01 and 0.05 respectively. The model separates composition, particle volume, permeability and focal field contributions and gives absolute polarizability for specified model diameters.

\noindent\textbf{Conclusions:} The measurements show preparation-dependent trapping behaviour and the calculations quantify optical contributions consistent with our assumptions. Polarizability inference for a given sample requires particle size, composition and drag and focal field calibration. This combined approach allows quantitative interpretation of optical measurements on individual mesoporous particles.

\end{abstract}
\begin{keyword}
Mesoporous silica \sep Optical trapping \sep Polarizability \sep Gold nanoparticles \sep Effective medium \sep Hydrodynamics
\end{keyword}
\end{frontmatter}
\section{Introduction}

Mesoporous silica has a large internal surface area and adjustable interfaces within a mechanically stable framework. Thus, mesoporous silica can be used for molecular loading, controlled release, chemical separations, and surface functionalization. One of the most significant challenges facing nanomedicine is the development of carriers with sufficient loading capacity and the right release kinetics. Stability, biocompatibility, and other constraints on particle design impose additional challenges~\cite{FutureMedicine}. Supramolecular templating enables chemical selectivity including chiral resolution~\cite{Yanan18}. The characterization of these materials therefore requires consideration of both the solid framework and the material in the pores.

Ensemble measurements characterize the average composition and structure of a preparation. Individual particles can differ in size, surface functionality, pore accessibility, and loading. These variations affect the response of a batch and complicate comparisons between composition and function. Single-particle measurements allow these differences to be examined while tracking the same particle through a sequence of controlled perturbations. Optical trapping is useful in this setting because the light field confines the particle while its Brownian motion reports the local mechanical restoring force.

Since the demonstration of the single-beam gradient-force trap~\cite{Ashkin:86}, optical tweezers have become established tools for force measurement and individual-object manipulation. Their applications include molecular motor mechanics~\cite{Visscher:99}, RNA-polymerase stepping~\cite{Abbondanzieri:05}, and nonlinear optical response from functionalized spheres~\cite{Vidal:08}. Related single-particle optical characterization has also resolved collective emission from individual diamond nanocrystals~\cite{Bradac2017}. Modern developments cover structured optical fields, torque measurements, and measurements in complex fluids~\cite{Volpe2023}. 

Porosity is a separate optical problem. In aqueous suspension accessible pores can fill with water and decrease the dielectric contrast between composite particle and surrounding liquid. Wang et al.~\cite{Wang12} found weaker trapping of controlled-pore glass beads than solid beads and interpreted this in terms of effective refractive index and hydrodynamic resistance. Their particle sizes and trap geometry are different from those of the present AMS-6 system but their results show that optical contrast and permeability play roles. More recently, Sadri et al.~\cite{Sadri2026} used random optical fields to distinguish the motility of pristine and surface-modified mesoporous silica in a microfluidic environment. The present work considers individual particles held in a focused trap and characterized through their relaxation spectra.

The optical response of a composite system depends on the frequency-dependent permittivities of its constituents. At the trapping wavelength, silica and water are approximated as weakly absorbing materials with real refractive indices. Under the $\exp(-i\omega t)$ convention, gold exhibits a complex dielectric function whose real component is negative and whose absorptive component is positive~\cite{JohnsonChristy1972}. The relative strengths of the gradient force, scattering, and absorption are governed by the inclusion’s geometry and particle size. Near-infrared optical-trapping experiments with gold nanoparticles demonstrate enhanced optical response together with photothermal effects~\cite{Seol2006}, motivating consideration of both mechanisms in gold-containing porous particles.

Calcination and solvent extraction modify the silica network and its internal surfaces in different ways. Calcination removes the organic template and can cause contraction, whereas solvent extraction can leave residual organic material. An optical comparison must account for changes in particle volume, silica fraction, pore liquid, and surface composition. Treating these changes separately allows the measured corner-frequency response to be interpreted in terms of the associated optical and hydrodynamic effects.

Effective medium theory treats material with subwavelength inclusions through an effective permittivity. Maxwell--Garnett~\cite{MaxwellGarnett1904} and Bruggeman~\cite{Bruggeman1935} theories make different assumptions about the arrangement of the constituents. Their applicability therefore depends on morphology. Maxwell--Garnett predictions can remain accurate over a substantial porosity range for particular structures~\cite{Brandt2024}. Such results motivate comparisons between structural models while emphasizing the need to specify the geometry represented by each approximation.

We compare the reported stiffness and corner-frequency trends of three AMS-6 preparations with calculated effective-medium polarizabilities for explicitly specified compositions. The analysis connects constituent optical constants, composite permittivity, particle polarizability, and trap dynamics. Experimental quantities and illustrative model inputs are identified separately throughout. This distinction supports interpretation of the measurements and defines the additional information needed for a particle-specific comparison.

\section{Experiment and methodology}

\subsection{Optical arrangement and microfluidic chamber}

\begin{figure}[!tbp]
\centering\includegraphics[width=\columnwidth]{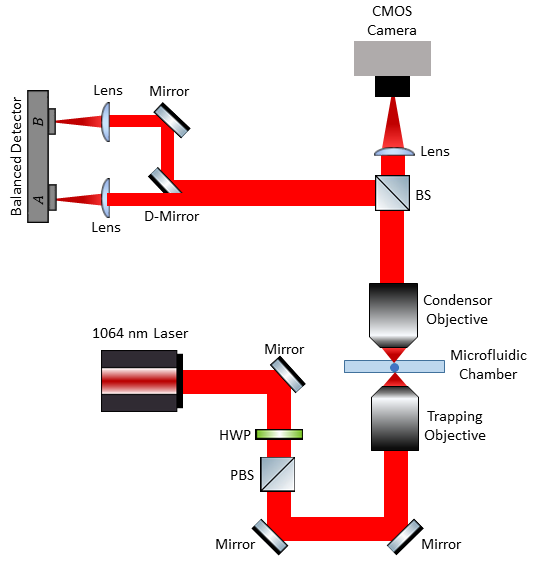}
\caption{Experimental optical-tweezers arrangement. BS denotes beam splitter, HWP half-wave plate, and PBS polarizing beam splitter. }
\label{Setup}
\end{figure}

The optical-trapping experiments were performed in the Diamond Nanoscience Laboratory at Macquarie University, Sydney, Australia. The optical arrangement is shown in Fig.~\ref{Setup}. A continuous-wave 1064-nm Nd:YAG laser was coupled into a single-mode fiber to produce a Gaussian TEM$_{00}$ beam and then collimated. A half-wave plate and polarizing beam splitter controlled the incident power. Two steering mirrors directed the beam into the back aperture of a 1.3-NA oil-immersion trapping objective. The beam slightly overfilled the aperture to use the available focusing angle. The experimental description gives a focused spot size of 226~nm. This value is retained as a reported apparatus parameter; its conversion to a Gaussian $\exp(-2)$ intensity radius requires the original spot-size definition and focal-field calibration.

The sample was contained in a custom microfluidic chamber with dimensions $50\times500\times50{,}000$~$\mu$m. The chamber allowed a dilute suspension to be injected and the surrounding liquid replaced while a single particle was trapped. It was mounted on a three-axis piezo nanopositioner above trapping objective whose working distance is 0.2 ~mm. Light passed through immersion oil and the chamber glass before entering aqueous sample; position of chamber was adjusted so that focus was brought into the sample.

The description of the experiment shows that trapping is weaker when the focus was moved deeper into the chamber (sensitivity to axial aberration at interfaces). Measurements were therefore made near the bottom of the chamber. The lateral position was changed between particles and vertical setting kept fixed. This procedure makes the nominal optical geometry more consistent. The actual particle--wall separation is still an additional hydrodynamic parameter because radii and equilibrium positions of particles can differ across preparations.

Forward scattered light was collected with a condenser objective (NA 0.25, working distance 10.6~mm). A beam splitter directed the light onto a balanced photodetector and a CMOS camera. The D-mirror on translation stage divided the detection beam and the camera monitored the sample. The objectives were fixed during acquisition while the chamber provided translational adjustment.

\subsection{AMS-6 preparations}

AMS-6 is synthesized by anionic surfactant templating with alkoxysilane co-structure directing agent~\cite{MesoporousAMS6}. Three preparations were examined: calcined, solvent extracted and gold loaded particles. Template was removed in heat treatment of the calcined preparation and solvent extraction of the extracted preparation. As-synthesized mesoporous silica studies show that proton diffusion and surfactant release depend on pore geometry and connectivity~\cite{Extracted} so these observations give transport context for each preparation. Hydrothermal synthesis studies also show that treatment conditions can change phase and texture of AMS-6~\cite{cm702440n}. Experimental description says particle size contracts about 5\% after calcination relative to extracted preparation; this value is retained here.

The third preparation formed gold nanoparticles by reduction of HAuCl4 in the porous material. The synthesis reported here represents gold in the pore network; uniformity, inclusion size and loading are separate characterizations. Optical model incorporation is by a given volume fraction of gold and compares spatial arrangements. Metal formation within a matrix has been studied elsewhere for optical fabrication (Shukla2010); reduction chemistry and distribution in AMS-6 are specific to the preparation considered here.

The three samples are called calcined, solvent-extracted and gold loaded. In the optical model the first two samples have silica, pore liquid and any organic material; the third sample has an additional metallic phase. This physical description associates optical constants with chemical constituents and keeps geometric fractions in calculations.

\subsection{Single-particle acquisition}

Each preparation was dispersed in water at low concentration and injected into the chamber. Once one particle was trapped the suspension was gently replaced with water so that no more particles entered focus. Camera images were used to monitor trap occupancy. Multiple particles from each preparation were then processed similarly.

For each trapped particle we recorded measurements at increasing laser power settings. Each record lasted 10~s at a sampling rate of 40~kHz, corresponding to a sampling interval of 25~$\mu$s and 400,000 samples. The Nyquist frequency was 20~kHz, and the nominal full-record frequency spacing was 0.1~Hz. Power sequence was ended when desired maximum power was reached or the particle escaped and acquisition was repeated with another particle. Sample temperature was reported as 293~K.

The power of the laser before the objective is denoted by $P_{\rm obj}$. The power relevant to an absolute focal-force calculation is $P_f=\mathcal T P_{\rm obj}$, where $\mathcal T$ is the optical transmission to the focus. Experimental powers are retained at their reported measurement plane; in the numerical examples, focal power is explicitly given.

\begin{table*}[!tbp]
\caption{Experimental information and inputs used in the theoretical calculations.}
\label{tab:inputs}
\centering\small
\begin{tabular}{>{\raggedright\arraybackslash}p{0.23\textwidth}>{\raggedright\arraybackslash}p{0.28\textwidth}>{\raggedright\arraybackslash}p{0.41\textwidth}}
\toprule
Quantity & Value or specification & Role in the present analysis\\

\midrule

Laser wavelength & 1064 nm & Trapping wavelength; used for all optical constants.\\

Trapping objective & NA 1.3; 0.2-mm working distance & Apparatus; absolute force requires calibrated focal fields.\\

Collection objective & NA 0.25; 10.6-mm working distance & Reported forward-scattering detection arrangement.\\

Reported focal spot descriptor & 226 nm & Retained apparatus value; a Gaussian radius requires definition and calibration.\\

Chamber dimensions & $50\times500\times50{,}000$ $\mu$m & Reported geometry; trapping was near the bottom wall.\\

Acquisition & 10 s; 40 kHz & 400,000 samples; 0.1 Hz nominal full record spacing.\\

Nominal temperature and viscosity & 293 K; $1.002\times10^{-3}$ Pa s & Reported conditions for the original Stokes-based stiffness conversion.\\

Particle diameter and composition & Particle-specific values required & Experimentally determined absolute diameter, porosity and gold loading are used to make a quantitative comparison.\\

Numerical composition domain & $p$ = 0.10 - 0.60; $g$ = 0 - 0.05 & Volume-conserving fractions used to illustrate the model.\\

Numerical reference diameter & 50 nm & Used to define absolute polarizabilities and cross sections.\\

Numerical Gaussian radius & $w_0$ = 0.50 $\mu$m & Used in examples of force calculation.\\

Hydrodynamic permeability & Characterized by $a/\sqrt K$ & Used in a sensitivity analysis; measured value is needed for each specimen.\\

\bottomrule

\end{tabular}

\end{table*}

The table~\ref{tab:inputs} describes the experimental conditions and model inputs, including averages of fitted corner frequencies, statistical standard deviations, and subsequent conversion to stiffness.

Reproducing the uncertainty estimates requires sample counts, grouping of repeated records and individual particles as well as propagation of uncertainties through stiffness conversion. 

\subsection{Brownian spectrum and corner-frequency extraction}

For one detected coordinate $x$, the overdamped Langevin equation near the trap equilibrium is~\cite{LangevinEq}
\begin{equation}
\gamma\dot x+\kappa x=\xi(t),\qquad
\langle\xi(t)\xi(t')\rangle=2k_BT\gamma\delta(t-t').
\label{eq:langevin}
\end{equation}
Here $\gamma$ is the drag coefficient in that coordinate, $\kappa$ is the local stiffness, and $\xi$ is the thermal force. The one-sided displacement spectrum in units of m$^2$/Hz is
\begin{equation}
S_x(f)=\frac{k_BT}{\pi^2\gamma}\frac{1}{f^2+f_c^2},
\qquad f_c=\frac{\kappa}{2\pi\gamma}.
\label{eq:psd}
\end{equation}
The integral over non-negative frequencies gives $k_BT/\kappa$, consistent with equipartition~\cite{BergSorensen2004}. The corner frequency therefore specifies the mechanical relaxation rate $2\pi f_c$.

For a locally linear detector, $V_d=b_{\rm det}x+v_n$, the voltage spectrum for uncorrelated detector noise is $S_V=b_{\rm det}^2S_x+S_n$. The detector sensitivity $b_{\rm det}$ sets the spectral amplitude, while the Lorentzian corner frequency follows from the frequency dependence of the spectrum. Fitting $f_c$ therefore allows a stiffness estimate when the drag coefficient is known. Frequency-dependent detector response, filtering and aliasing must be taken into account for precision calibration. The experiment reported here used Lorentzian fits (a standard calibration method)~\cite{2017OTMa}. Here we assume locally harmonic force, overdamped motion, weak cross coordinate coupling and detector response that is approximately flat over the fit interval.

The original stiffness conversion used spherical Stokes drag,
\begin{equation}
\gamma_{\rm St}=3\pi\eta D,\qquad
\kappa_{\rm St}=2\pi\gamma_{\rm St}f_c,
\label{corner_freq}
\end{equation}
with particle diameter $D$ and the water viscosity $\eta=1.002\times10^{-3}$~Pa~s used in the reported conversion~\cite{WaterViscosity}. This is a rounded room-temperature value near 20~$^\circ$C (293.15~K); the nominal experimental temperature was reported as 293~K. Temperature-specific viscosity can be evaluated using IAPWS formulation~\cite{IAPWS2008}. The numerical diameter used in each original conversion is an input required for reproducing absolute stiffness values from corner frequencies. Porous flow and confinement are explicitly considered in Sec.~\ref{sec:hydro}.

\section{Experimental results}

\subsection{Power spectra of a single calcined particle}

\begin{figure}[!ht]
\centering
\includegraphics[width=\columnwidth]{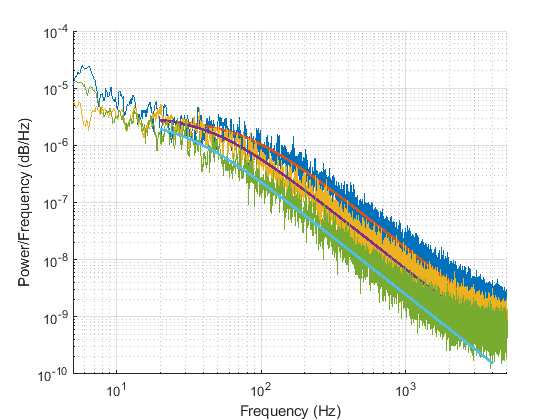}
\caption{Original spectra and Lorentzian fits for one calcined particle for the three recorded laser powers. Fitted corner frequencies are 73.55 Hz at 157 mW, 48.91 Hz at 106.9 mW, and 32.54 Hz at 72.2 mW. The original ordinate is reproduced; only the fitted corner frequencies enter this analysis. Absolute units of spectral density require normalization of the detector.}
\label{C_cf_range}
\end{figure}

Figure~\ref{C_cf_range} shows the reported power spectra and Lorentzian fits for one calcined particle. The fitted corner frequencies are 32.54~Hz at 72.2~mW, 48.91~Hz at 106.9~mW, and 73.55~Hz at 157~mW. Their increase with laser power corresponds to faster relaxation toward equilibrium. The original ordinate is labeled dB/Hz but displays positive power-of-ten ticks, so interpretation of spectral amplitudes requires confirmation of the underlying normalization. The fitted corner frequencies are retained as frequency-domain results. For a fixed drag coefficient, their increase indicates increasing trap stiffness.

The three pairs provide some limited consistency checks without having to digitize the curves. The ratios of $f_c/P_{\text{obj}}$ are approximately 0.469, 0.458, and 0.451 Hz/mW, for the high, intermediate and low power cases respectively. A least-squares fit to the three reported pairs provides a slope of 0.484 Hz/mW, and an intercept of approximately $-2.6$ Hz. These values apply only to the single particle illustrated. Individual uncertainties, and the entire population of the data, are necessary to perform a weighted fit and make a statistical analysis of the intercept. The calculated ratios provide an approximation, in numerical form, of what is already present in the experimental data.

\subsection{Variation across particles and preparations}

\begin{figure}[!t]
\centering\includegraphics[width=\columnwidth,height=0.72\textheight,keepaspectratio]{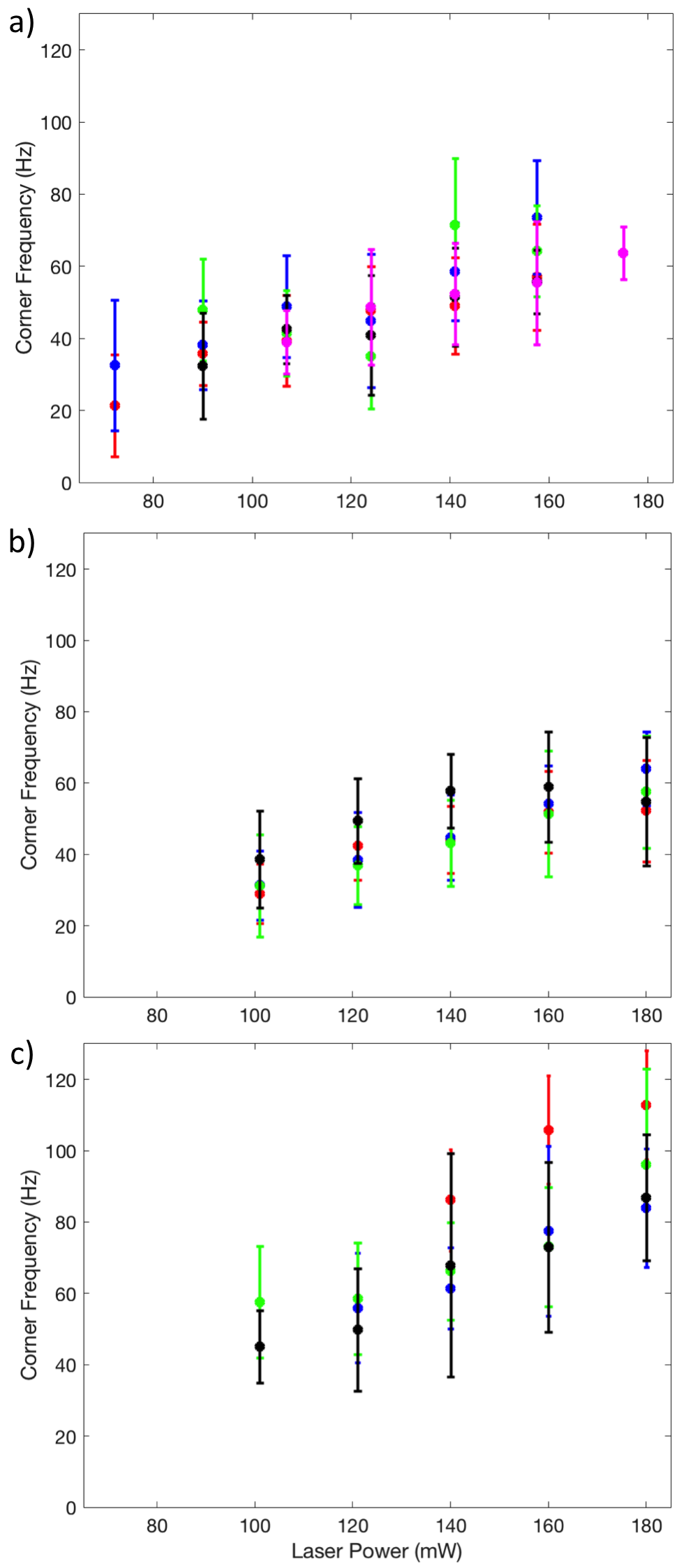}
\caption{Original corner-frequency measurements versus laser power for (a) calcined, (b) solvent-extracted, and (c) gold-loaded mesoporous silica particles. Colors distinguish individual-particle measurements within each panel.}
\label{EachParticle}
\end{figure}

Figure~\ref{EachParticle} shows the measured corner-frequency curves for calcined, solvent-extracted, and gold-loaded particles. Different traces represent individual particles. The observed spread can reflect variations in outer dimensions, optical contrast, and hydrodynamic resistance. Individual traces retain this variability, while averages summarize the response of each preparation.

The gold-loaded preparation shows substantial variation between traces. Variation in gold content or distribution is one contribution. Particle size, accessible pore volume, surface groups and position relative to the chamber wall are other contributions. The optical calculation below shows how these variables enter the response so a mechanistic interpretation of the dispersion can be guided by it.

The average stiffness estimates and linear fits are shown in Fig.~\ref{AverageValue}. Under the original Stokes-drag conversion, the gold-loaded group has the largest stiffness, followed by the calcined and solvent-extracted groups. Relating this ordering to composition-dependent polarizability requires both the conversion from $f_c$ to $\kappa$ and the conversion from $\kappa$ to an electromagnetic response.

\subsection{Measured and inferred quantities}

Three levels of interpretation are relevant. The fitted corner frequency is the directly reported dynamical observable. A stiffness estimate follows from a chosen drag coefficient. Polarizability is then inferred using an optical-field calibration and an electromagnetic force model. Each step requires additional physical information, so the precision of the final estimate depends on the calibration of the preceding steps.

For a single particle at constant temperature and position, a nearly linear $f_c(P)$ is consistent with a linear optical response and approximately power-independent drag. Comparisons between particles also involve variations in diameter $D$, permeability, and effective permittivity. Ratios of corner-frequency slopes can therefore be interpreted as ratios of optical responses only after the associated drag and focal-field factors are accounted for. This is relevant to the reported calcination-induced shrinkage.

The reported curves show different responses across the three preparations. Establishing the statistical separation of their populations additionally requires sample counts, error-bar definitions, and the underlying measurement uncertainties. In the following sections possible polarizabilities are calculated from physically defined compositions, sensitivity is studied and how those calculations can be connected to the measured relaxation rates. The numerical compositions are just examples. They show dependence of the response and make the forward calculation reproducible.

\par\addvspace{10pt}

\noindent\begin{minipage}{\columnwidth}
\setlength{\abovecaptionskip}{4pt}
\centering\includegraphics[width=\columnwidth]{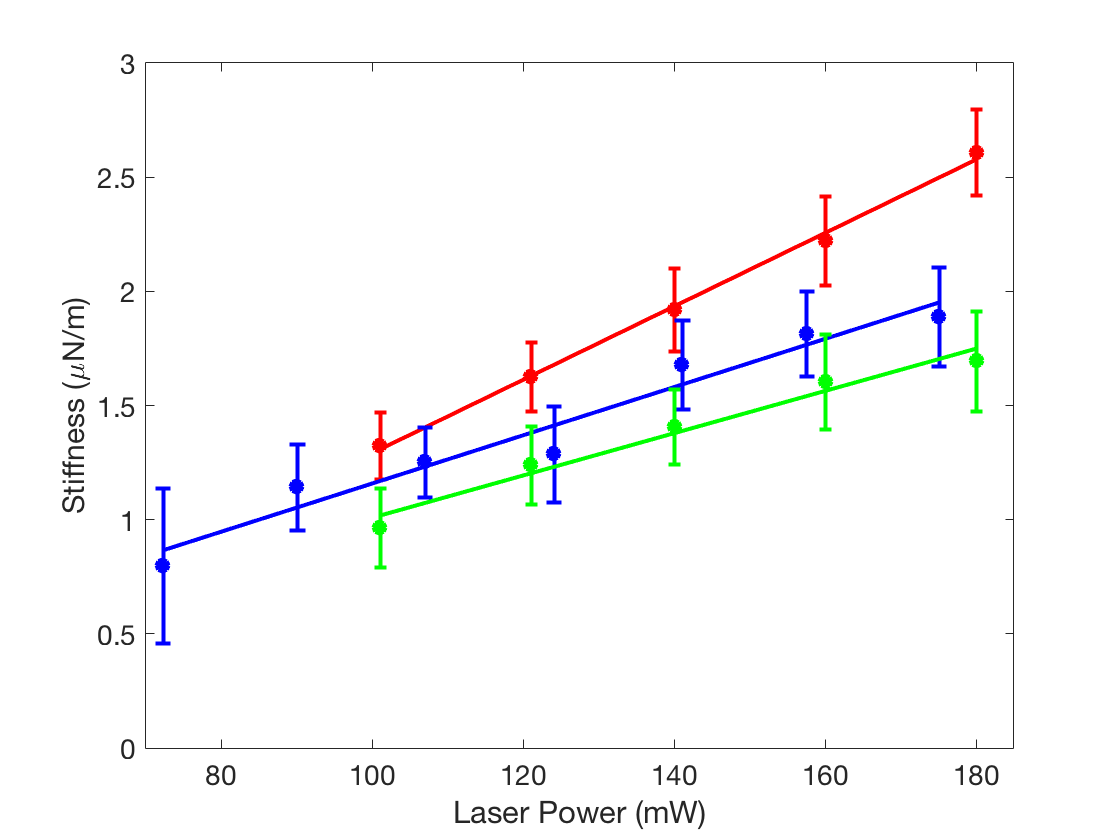}
\captionof{figure}{Average stiffness estimates and fitted linear power dependence. Red denotes gold-loaded particles, blue calcined particles, and green solvent-extracted particles. The error bars and fits are retained from the experimental analysis, which used spherical Stokes drag.}
\label{AverageValue}
\end{minipage}\par\addvspace{10pt}

\section{Electromagnetic theory}
\label{sec:em}

\subsection{Permittivity convention and the dipole boundary problem}

All dielectric functions are here relative permittivities at angular frequency $\omega=2\pi c/\lambda_0$, with $\lambda_0=1064$~nm. A constituent with complex refractive index $\widetilde n_j=n_j+i k_j$ has $\epsilon_j=\widetilde n_j^2$. Fields use the time dependence $\exp(-i\omega t)$, so a passive absorbing constituent has $\operatorname{Im}\epsilon_j>0$. The ambient liquid has approximately real $\epsilon_m=n_m^2$. The SI polarizability is defined by $\mathbf p=\alpha\mathbf E_0$, where $\mathbf E_0$ is the applied local field in the surrounding liquid and $\alpha$ has units F~m$^2$.

For a homogeneous sphere of radius $a$ and relative permittivity $\epsilon_p$, the quasistatic potentials in an applied field along $z$ can be written
\begin{align}
\Phi_{\rm out}&=-E_0r\cos\theta+\frac{A\cos\theta}{r^2},\\
\Phi_{\rm in}&=-B E_0r\cos\theta.
\end{align}
Continuity of the potential and of the normal displacement field at $r=a$ gives
\begin{equation}
B=\frac{3\epsilon_m}{\epsilon_p+2\epsilon_m},\qquad
A=a^3E_0\frac{\epsilon_p-\epsilon_m}{\epsilon_p+2\epsilon_m}.
\end{equation}
Comparing the outside potential with that of a dipole in the medium, $\Phi_d=p\cos\theta/(4\pi\epsilon_0\epsilon_m r^2)$, yields
\begin{equation}
\alpha_0=4\pi\epsilon_0\epsilon_m a^3
\frac{\epsilon_p-\epsilon_m}{\epsilon_p+2\epsilon_m}
=3\epsilon_0\epsilon_m V
\frac{\epsilon_p-\epsilon_m}{\epsilon_p+2\epsilon_m},
\label{eq:alpha}
\end{equation}
where $V=4\pi a^3/3=\pi D^3/6$. This boundary-value derivation fixes the medium-permittivity factor and the units. It also shows explicitly that the driving field is the field in the external liquid.

For a homogenized particle, $\epsilon_p$ is replaced by $\epsilon_{\rm eff}$. A convenient dimensionless measure is
\begin{equation}
q=\frac{\alpha_0}{\epsilon_0 V}
=3\epsilon_m\frac{\epsilon_{\rm eff}-\epsilon_m}
{\epsilon_{\rm eff}+2\epsilon_m}.
\label{eq:q}
\end{equation}
The factor $q$ isolates the composition-dependent response from the outer volume. A specified diameter converts it to an absolute polarizability through $\alpha_0=q\epsilon_0\pi D^3/6$. For a transparent particle, $q$ is real. A metal-containing particle has real and imaginary parts that describe different aspects of the optical response.

\subsection{Constituent fractions and pore occupancy}

Let $p$ denote the fraction of the particle's outer volume available to the pore region, including its liquid and any material occupying that region. Let $g$ denote the gold volume fraction and $o$ the residual-organic volume fraction, relative to the outer volume. Then

\begin{equation}
f_s=1-p,\quad f_w=p-g-o,\quad f_{\rm Au}=g,\quad f_o=o
\label{eq:fractions}
\end{equation}

with $0\leq g+o\leq p<1$ and $\sum_jf_j=1$. Fixing $p$ during gold loading means that part of the liquid-filled pore volume is replaced. This definition prevents a second mixing step from inadvertently changing the silica fraction.

For open pores filled with water, the working approximation is $\epsilon_w=\epsilon_m$. For a different pore liquid, $\epsilon_w$ is replaced by its measured optical permittivity. Air-filled pores represent a different material configuration, applicable when a gas fraction is present. The pore liquid contributes to the effective permittivity even when it exchanges with the surrounding fluid.

Calcination changes the parameters $p$ and $D$, and may also be accompanied by changes in the silica skeleton. Solvent extraction may also leave behind an organic phase $o$, of permittivity $\epsilon_o$. This description associates each optical parameter with a material phase and treats post-treatment through changes in composition and geometry. A residual surface layer can alternatively be represented by an explicit shell when its thickness and location are known.

\subsection{Multiphase Maxwell--Garnett construction}

For small spherical inclusions in a continuous silica host, define the local contrast factors
\begin{equation}
L_j=\frac{\epsilon_j-\epsilon_s}{\epsilon_j+2\epsilon_s},\qquad
S=(p-g-o)L_w+gL_{\rm Au}+oL_o.
\label{eq:S}
\end{equation}
The multiphase Maxwell--Garnett relation is
\begin{equation}
\frac{\epsilon_{\rm eff}-\epsilon_s}
{\epsilon_{\rm eff}+2\epsilon_s}=S,
\end{equation}
which gives the explicit solution
\begin{equation}
\epsilon_{\rm eff}=\epsilon_s\frac{1+2S}{1-S}.
\label{eq:mg}
\end{equation}
This construction generalizes the host--inclusion relation~\cite{MaxwellGarnett1904} while conserving the phase fractions in Eq.~\eqref{eq:fractions}. For an unloaded particle, $g=o=0$, it reduces to
\begin{equation}
\epsilon_{\rm por}(p)=\epsilon_s
\frac{\epsilon_w+2\epsilon_s+2p(\epsilon_w-\epsilon_s)}
{\epsilon_w+2\epsilon_s-p(\epsilon_w-\epsilon_s)}.
\label{eq:mgwater}
\end{equation}

Equation~\eqref{eq:mg} assumes local, isotropic constituent responses and a morphology represented by small inclusions within a host. The pore and inclusion scales must be well below the optical wavelength in the material. Interconnected channels, nonspherical inclusions, clustering, and interface chemistry can change the local-field factors. The formula therefore provides an idealized structural approximation for AMS-6. A full morphology-specific calculation would consider the pore architecture and metal distribution as well.

Limiting cases check the normalization: at $p=g=o=0$, the particle is pure silica. At $p=1$ and $g=o=0$, the algebraic continuation gives water and hence $q=0$ when the surrounding liquid is also water. Vanishing dielectric contrast makes the particle electromagnetically indistinguishable from its surroundings. The all-water limit is a mathematical consistency test: it lies outside the physical description of a silica particle with solid network.

\subsection{Alternative mixing descriptions}

The dependence on homogenization assumptions is assessed using two comparisons. In a sequential construction, the water fraction within the non-gold component is

\begin{equation}
p_h=\frac{p-g}{1-g}
\end{equation}

at $o=0$. First evaluate $\epsilon_h=\epsilon_{\rm por}(p_h)$, and then embed a gold fraction $g$ in that effective host:

\begin{equation}
\epsilon_{\rm seq}=\epsilon_h
\frac{\epsilon_{\rm Au}+2\epsilon_h+2g(\epsilon_{\rm Au}-\epsilon_h)}
{\epsilon_{\rm Au}+2\epsilon_h-g(\epsilon_{\rm Au}-\epsilon_h)}.
\label{eq:seq}
\end{equation}

The normalization ensures that the final silica fraction is $(1-g)(1-p_h)=1-p$. The sequential and direct constructions preserve the same phase fractions while making different assumptions about the local environment of the gold inclusions.

Bruggeman's alternative solution~\cite{Bruggeman1935} is:

\begin{equation}
\sum_j f_j\frac{\epsilon_j-\epsilon_B}{\epsilon_j+2\epsilon_B}=0.
\label{eq:brug}
\end{equation}

For complex constituents, this equation can have multiple solutions. The passive branch is followed continuously from the positive silica--water solution at $g=0$ as gold loading is increased in small steps. At each step, continuity and a non-negative imaginary part are checked to identify the physical branch.

Agreement between the mixing models indicates limited sensitivity to these particular homogenization choices within the tested range. Differences between them quantify the structural model dependence under shared optical constants and phase fractions.

\subsection{Optical constants at the trapping wavelength}

The silica refractive index follows from Malitson's Sellmeier relation~\cite{Malitson1965}, with $\lambda_0$ expressed in micrometers:
\begin{align}
\epsilon_s-1={}&\frac{0.6961663\lambda_0^2}{\lambda_0^2-0.0684043^2}
+\frac{0.4079426\lambda_0^2}{\lambda_0^2-0.1162414^2}\nonumber\\
&+\frac{0.8974794\lambda_0^2}{\lambda_0^2-9.896161^2}.
\end{align}

At 1.064 $\mu$m, we find $n_s=1.449631$ and $\epsilon_s=2.101430$. We take $n_w=1.326$, in accordance with a rounded interpolation of the water data of Hale and Querry~\cite{HaleQuerry1973}, and hence $\epsilon_m=\epsilon_w=1.758276$. Their water dataset is specified at 25 $^\circ$C; this rounded optical input is used for the examples, while the experimental drag conversion uses the reported 293 K viscosity. A precision comparison would use the optical constants at the temperature of the sample.

For gold, Johnson and Christy's tabulated values bracketing the laser wavelength are $(n,k)=(0.22,6.350)$ at 0.984~$\mu$m and $(0.27,7.150)$ at 1.088~$\mu$m~\cite{JohnsonChristy1972}. Linear interpolation of $n$ and $k$ in wavelength gives
\begin{align}
n_{\rm Au}&=0.258462,\qquad k_{\rm Au}=6.965385,\\
\epsilon_{\rm Au}&=(n_{\rm Au}+ik_{\rm Au})^2\nonumber\\
&=-48.449780+3.600568i.
\label{eq:gold}
\end{align}
The interpolation operation is part of the numerical specification. These are bulk-film optical constants used as an explicit baseline for the inclusions; surface scattering, very small particle dimensions, and chemical interfaces may modify the dielectric response of actual embedded nanoparticles.

At this wavelength, the isolated spherical-inclusion condition $\operatorname{Re}(\epsilon_{\rm Au}+2\epsilon_s)=0$ is far from being satisfied. The calculated enhancement for dilute dispersed inclusions thus follows from their off-resonant complex contrast. Changes in particle shape, coupling, or shell geometry can move resonances and alter this conclusion, which is one reason to compare structural models.

\subsection{Core--shell and multilayer particles}

An explicit concentric structure can be treated by the same electrostatic boundary conditions used for the homogeneous sphere. For a core of permittivity $\epsilon_c$, a shell of permittivity $\epsilon_l$, and a core-to-total volume ratio $t=(a/b)^3$, define
\begin{equation}
\mathcal E(\epsilon_c,\epsilon_l,t)=\epsilon_l
\frac{\epsilon_c+2\epsilon_l+2t(\epsilon_c-\epsilon_l)}
{\epsilon_c+2\epsilon_l-t(\epsilon_c-\epsilon_l)}.
\label{eq:layer}
\end{equation}
Substituting this equivalent permittivity into Eq.~\eqref{eq:alpha} reproduces the electrostatic dipole response of the coated sphere~\cite{BohrenHuffman}. Appendix~\ref{app:layers} gives the explicit numerator and denominator in the external medium.

For several concentric layers with outer radii $r_1<r_2<\cdots<r_N$, the recurrence is
\begin{equation}
E_1=\epsilon_1,\qquad
E_j=\mathcal E\!\left(E_{j-1},\epsilon_j,
\frac{r_{j-1}^3}{r_j^3}\right).
\label{eq:recurrence}
\end{equation}
The final $E_N$ enters Eq.~\eqref{eq:q} with the full outer volume. This recurrence retains layer thickness and order. An arithmetic average of layer permittivities would discard the interface boundary conditions that determine the dipole response.

Concentric shells are treated here as a structural comparison. The reported synthesis describes distributed gold in AMS-6, so the dispersed-inclusion model is the principal numerical scenario. A continuous metallic shell is a different topology and can yield a very different optical response for the same total gold fraction. Experiments on coated microspheres show that geometry and scattering can strongly influence trapping ~\cite{Bormuth2008}.

\subsection{Finite-size response and radiation reaction}

The quasistatic size parameter is
\begin{equation}
x=k_ma=\frac{\pi n_mD}{\lambda_0},\qquad k_m=\frac{2\pi n_m}{\lambda_0}.
\end{equation}
The dipole approximation is controlled when $x\ll1$ and internal retardation is also small. For a weakly absorbing effective dielectric sphere this additionally requires a small internal size parameter. The reference diameter $D_0=50$~nm, gives $x=0.1958$ in water; the validity plot compares the static result with the electric-dipole Mie coefficient.

For scattering and absorption, a leading radiation-reaction correction is~\cite{Draine1988}
\begin{equation}
\alpha=\frac{\alpha_0}
{1-i k_m^3\alpha_0/(6\pi\epsilon_0\epsilon_m)}.
\label{eq:rr}
\end{equation}
In a lossless surrounding medium, the corresponding dipole cross sections are
\begin{align}
C_{\rm ext}&=\frac{k_m}{\epsilon_0\epsilon_m}\operatorname{Im}\alpha,\\
C_{\rm sca}&=\frac{k_m^4}{6\pi(\epsilon_0\epsilon_m)^2}|\alpha|^2,\\
C_{\rm abs}&=C_{\rm ext}-C_{\rm sca}.
\label{eq:cross}
\end{align}
These relations separate dissipation from reradiation. For a lossless particle, Eq.~\eqref{eq:rr} supplies the imaginary component needed for scattering while maintaining zero material absorption to this order.

Dynamic depolarization and higher multipoles become relevant as the size increases. For a homogeneous effective sphere, the exact electric-dipole Mie contribution can be represented as
\begin{equation}
\alpha_{a_1}=\frac{6\pi i\epsilon_0\epsilon_m}{k_m^3}a_1,
\label{eq:mie}
\end{equation}
with outgoing-wave and time conventions as specified above. Appendix~\ref{app:mie} defines $a_1$. This comparison tests the static electric-dipole response; a complete wave-optical trapping calculation at larger sizes also includes magnetic and higher-order terms and the focused incident field~\cite{BohrenHuffman,Gieseler2021}. In the distinct limit of particles much larger than the wavelength, Ashkin developed a ray-optics treatment of gradient-force trapping~\cite{Ashkin1992}.

\section{From polarizability to trap dynamics}
\label{sec:force}

\subsection{Field curvature and conservative stiffness}

For a scalar linear polarizability in a slowly varying field, the gradient-force contribution is
\begin{equation}
\mathbf F_{\rm grad}=\frac{\operatorname{Re}\alpha}{4}
\boldsymbol\nabla|\mathbf E|^2
=\frac{\operatorname{Re}\alpha}{2n_m c\epsilon_0}\boldsymbol\nabla I,
\label{eq:force}
\end{equation}
where $I=n_mc\epsilon_0|\mathbf E|^2/2$ for a locally traveling wave. Expanding the field about an intensity maximum defines
\begin{equation}
\mathcal G_i=-\frac14\left.\frac{\partial^2|\mathbf E|^2}
{\partial x_i^2}\right|_0,\qquad
\kappa_i^{\rm grad}=\mathcal G_i\operatorname{Re}\alpha.
\label{eq:curvature}
\end{equation}
Thus a stiffness comparison depends on both material response and local field curvature. For the high-NA apparatus, $\mathcal G_i$ should be obtained from a calibrated vectorial field or a reference-particle measurement in the same geometry.

A paraxial Gaussian beam supplies a transparent analytical example. At the waist,
\begin{equation}
I(r,0)=\frac{2P_f}{\pi w_0^2}\exp(-2r^2/w_0^2),\qquad
z_R=\frac{\pi n_mw_0^2}{\lambda_0}.
\end{equation}
Expansion of the radial and axial intensity profiles gives
\begin{align}
\kappa_r^{\rm grad}&=\frac{4P_f\operatorname{Re}\alpha}
{\pi n_mc\epsilon_0w_0^4},\label{eq:kr}\\
\kappa_z^{\rm grad}&=\frac{2P_f\operatorname{Re}\alpha}
{\pi n_mc\epsilon_0w_0^2z_R^2}.
\label{eq:kz}
\end{align}
These expressions refer to the conservative gradient contribution. Radiation pressure shifts the axial equilibrium and modifies the derivative of the total force. Their use as numerical examples therefore requires the stated beam and dipole approximations.

For a dipole in a locally traveling wave, the radiation-pressure contribution has scale $n_m I C_{\rm ext}/c$ along propagation. In a focused field the force must be evaluated about the actual equilibrium. The stronger real polarizability of a loaded particle can increase the transverse restoring force while an accompanying extinction contribution changes axial stability. This distinction connects the optical constants to experimentally relevant confinement rather than equating larger polarizability with a universal increase in trapping performance.

\subsection{Permeability and wall effects}
\label{sec:hydro}

For an isolated permeable sphere, a Brinkman description introduces the permeability $K$ and the dimensionless inverse penetration length $\beta=a/\sqrt K$. One standard uniform-sphere resistance is~\cite{NEALE19731865}
\begin{align}
\gamma_{\rm por}&=6\pi\eta a\,\chi(\beta),\\
\chi(\beta)&=\frac{2\beta^2G(\beta)}{2\beta^2+3G(\beta)},\qquad
G(\beta)=1-\frac{\tanh\beta}{\beta}.
\label{eq:brinkman}
\end{align}
The impermeable limit is $\chi\to1$ as $\beta\to\infty$. For $\beta\ll1$, expansion of $\tanh\beta$ gives $\chi\sim2\beta^2/9$. The pore geometry therefore enters the dynamics through a transport property distinct from the optical porosity fraction. An explicit relation between $p$ and $K$ requires a structural flow model.

Combining Eq.~\eqref{eq:brinkman} with the measured relaxation frequency gives $\kappa=\chi\kappa_{\rm St}$ for this isolated-sphere model at fixed outer size. Equivalently, for a fixed physical stiffness, a reduction in drag increases $f_c$. This sign follows directly from Eq.~\eqref{eq:psd}. The same sign applies to a viscosity reduction when the other force and geometric factors remain fixed.

The measurements were taken near a chamber wall. For an impermeable sphere translating parallel to one no-slip planar wall, a standard far-wall expansion is~\cite{Goldman1967,Gieseler2021}
\begin{equation}
\frac{\gamma_{\parallel}}{\gamma_{\rm St}}\simeq
\left(1-\frac9{16}u+\frac18u^3-\frac{45}{256}u^4-\frac1{16}u^5\right)^{-1},
\label{eq:wall}
\end{equation}
where $u=a/h$ and $h$ is the center-to-wall distance. Normal translation has a different correction and the near-contact regime requires a more appropriate solution. Equation~\eqref{eq:wall} describes an impermeable reference problem; a confined permeable particle requires a combined hydrodynamic treatment or direct drag calibration. The isolated permeability correction and wall correction identify competing effects on resistance.

\subsection{Slope ratios and polarizability inference}

Let $s_i=df_{c,i}/dP_{\rm obj}$ denote the fitted slope for particle $i$, and write $\mathcal G_i=\mathcal T_iP_{\rm obj}\mathcal H_i$, where $\mathcal H_i$ is the field curvature per unit focal power. For a gradient-dominated coordinate with linear response, fixed focal curvature per unit power, and approximately fixed drag,
\begin{equation}
s_i=\frac{\mathcal T_i\mathcal H_i}{2\pi\gamma_i}
\operatorname{Re}\alpha_i.
\label{eq:slope}
\end{equation}
Two particles therefore satisfy
\begin{equation}
\frac{\operatorname{Re}\alpha_A}{\operatorname{Re}\alpha_B}
=\frac{s_A\gamma_A}{s_B\gamma_B}
\frac{\mathcal T_B\mathcal H_B}{\mathcal T_A\mathcal H_A}.
\label{eq:ratio}
\end{equation}
Matching the optical transmission and focal-field curvature makes the final ratio unity. Independently measured drag coefficients then allow polarizability ratio to be recovered from slopes measured independently and compared with composition model.

For the Gaussian radial example, Eq.~\eqref{eq:kr} gives the explicit inversion
\begin{equation}
\operatorname{Re}\alpha=
\frac{\pi n_mc\epsilon_0w_0^4}{4\mathcal T}
\frac{d\kappa_r}{dP_{\rm obj}}.
\label{eq:inversion}
\end{equation}
This fourth-power dependence on waist shows why the optical calibration is consequential. The illustrative $w_0$ used below is an independent model input and is kept distinct from the reported 226-nm spot-size descriptor.

\subsection{Linear response, nonlinear susceptibility, and heating}

Within linear electrodynamics, $\alpha(\omega)$ is independent of field amplitude and $\kappa$ is proportional to power at fixed geometry. Higher-order response requires material susceptibilities. A scalar effective third-order contribution at the driving frequency of a fixed linearly polarized field in a centrosymmetric isotropic medium can be written using peak complex field amplitude as

\begin{equation}
\mathbf P_\omega=\epsilon_0\left[\chi^{(1)}+
\frac34\chi^{(3)}|\mathbf E_\omega|^2\right]\mathbf E_\omega+\cdots.
\label{eq:nonlinear}
\end{equation}

The factor $3/4$ follows from the fundamental-frequency component of a cubed real harmonic field under this amplitude convention. Here $\chi^{(3)}$ is the scalar contraction appropriate to the specified linear polarization. The general third-order susceptibility is a fourth-rank tensor; arbitrary polarization requires its full contraction with the field components. Interfaces and local-field enhancement also influence the response of a composite. Surface nonlinear optics of functionalized spheres has been demonstrated experimentally~\cite{Vidal:08}, while assigning a nonlinear coefficient to AMS-6 requires its own optical measurement.

Another approach to power-dependent dynamics is through heating. A useful relation is

\begin{equation}
\frac{d\ln f_c}{dP}=\frac{d\ln\kappa}{dP}-\frac{d\ln\gamma}{dP}.
\label{eq:powerderivative}
\end{equation}

Heating due to absorption ($P_{\rm abs}=I C_{\rm abs}$ for a dipole) can alter viscosity and index of refraction and change the equilibrium position. In published optical trap experiments, it was shown that absorption of both liquid and particle can contribute to heating~\cite{Peterman2003,Seol2006}. In this case, the nominal temperature measurement is retained, and thermal effects are considered as an uncharacterized mechanism. The linear field-response relationship provides a defined reference against which such effects may be subsequently assessed.

\section{Numerical polarizability and analytical sensitivity}
\label{sec:numerics}

\subsection{Numerical specification and reproducibility}

The calculations employ Eqs.~\eqref{eq:fractions}--\eqref{eq:mg} with the optical constants in Sec.~\ref{sec:em}. The main parameter domain is $0.10\leq p\leq0.60$ and $0\leq g\leq0.05$, with the constraint that $g \leq p$. For the principal sweep, organic residue is set to zero, and is considered separately below. These fractions cover several possible structural cases; their values are fixed and independent of the experimental samples. The calculations for the upper-porosity cases are effective-medium extrapolations, and the alternative models are used to assess the structural sensitivity of the extrapolation.

The calculations used NumPy for array operations~\cite{NumPySoftware,Harris2020}, SciPy for root finding and spherical Bessel functions~\cite{SciPySoftware,Virtanen2020}, and Matplotlib for plotting~\cite{MatplotlibSoftware,Hunter2007}.

Consider $p=0.35$, $g=0.01$, and $o=0$. The silica, water, and gold fractions are respectively 0.65, 0.34, and 0.01. Substitution of their permittivities into Eq.~\eqref{eq:S}, followed by Eq.~\eqref{eq:mg}, gives
\begin{equation}
\epsilon_{\rm eff}=2.0504235+0.0007144i.
\end{equation}
The normalized polarizability is consequently
\begin{equation}
q=3(1.758276)
\frac{\epsilon_{\rm eff}-1.758276}{\epsilon_{\rm eff}+3.516552}
=0.2768161+0.0006414i.
\label{eq:workedq}
\end{equation}
For the explicit model diameter $D_0=50$~nm, the volume is $6.544985\times10^{-23}$~m$^3$ and the SI polarizability is
\begin{equation}
\alpha_0\simeq(1.6042\times10^{-34}+3.717\times10^{-37}i)
\ \mathrm{F\,m^2}.
\label{eq:workedalpha}
\end{equation}
The reference diameter is used to make units and magnitude concrete. For any other specified diameter in the static regime, multiply this value by $(D/D_0)^3$.

\begin{table}[tb]
\caption{Calculated normalized polarizability and absolute real polarizability for an illustrative $D_0=50$~nm sphere. Fractions are defined relative to outer particle volume. The absolute values have units $10^{-34}$~F~m$^2$.}
\label{tab:q}
\centering\small
\begin{tabular}{ccrrr}
\toprule
$p$ & $g$ & $\operatorname{Re}q$ & $\operatorname{Im}q$ & $\operatorname{Re}\alpha_0$\\
\midrule
0.20 & 0.00 & 0.25812 & 0.00000 & 1.4958 \\
0.20 & 0.01 & 0.32485 & 0.00064 & 1.8825 \\
0.20 & 0.05 & 0.58984 & 0.00316 & 3.4181 \\
0.35 & 0.00 & 0.20994 & 0.00000 & 1.2166 \\
0.35 & 0.01 & 0.27682 & 0.00064 & 1.6042 \\
0.35 & 0.05 & 0.54236 & 0.00317 & 3.1430 \\
0.50 & 0.00 & 0.16167 & 0.00000 & 0.9369 \\
0.50 & 0.01 & 0.22868 & 0.00064 & 1.3252 \\
0.50 & 0.05 & 0.49478 & 0.00318 & 2.8673 \\
\bottomrule
\end{tabular}
\end{table}

Table~\ref{tab:q} shows nine cases. For $p=0.35$, $g = 0.01$ increases $\operatorname{Re}q$ from 0.20994 to 0.27682, by approximately 31.9\%. With a gold fraction of 0.05, $\operatorname{Re}q = 0.54236$, about 2.58 times the unloaded value. The imaginary part increases similarly. These values apply to the specified composite model and wavelength. Absolute polarizability follows once the outer particle volume is specified.

\subsection{Porosity and gold loading}

\begin{figure*}[!t]
\centering\includegraphics[width=0.98\textwidth]{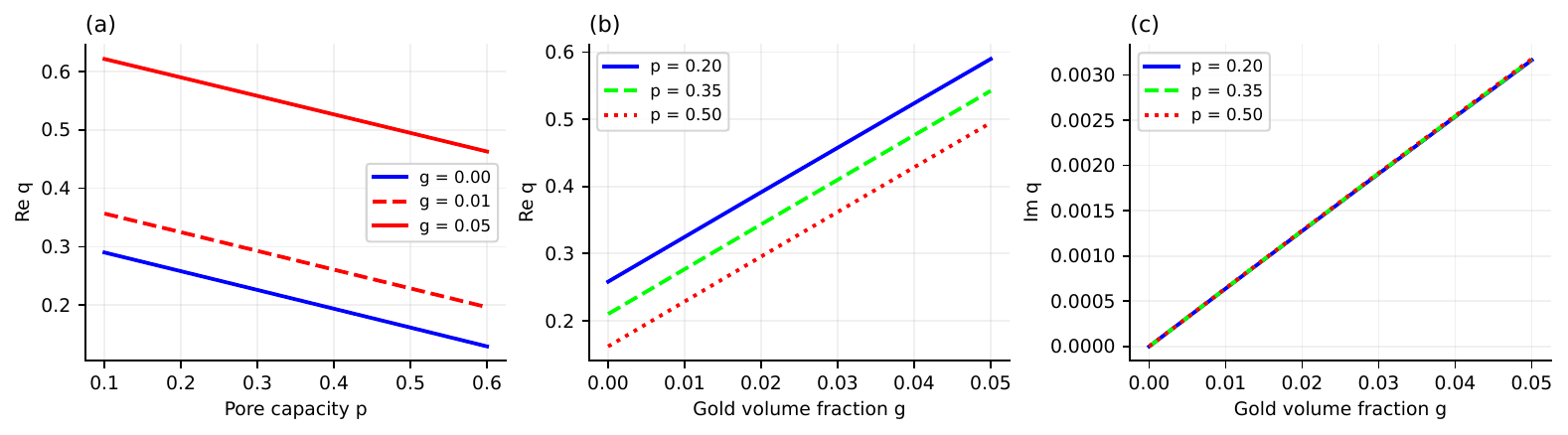}
\caption{Calculated composition dependence at 1064~nm from the multiphase Maxwell--Garnett model. (a) Real normalized polarizability vs. pore capacity at constant gold fractions. (b,c) Real and imaginary parts vs. gold fraction at three pore capacities. All fractions are model inputs; the surrounding and pore liquids are water. In (a) blue is the unloaded reference and red is the gold-loaded case with line styles showing different loading levels. In (b,c), colors and line styles distinguish the pore capacities indicated in the legends.}
\label{fig:composition}
\end{figure*}

Figure \ref{fig:composition} shows how porosity and loading enter independently. Increasing water-filled pore capacity at fixed gold fraction decreases silica fraction and real optical contrast. Increasing gold fraction at fixed pore capacity replaces water with a constituent with strong complex contrast with silica. Over the dilute range considered, this increases the real and imaginary parts of the polarizability. The enhancement is smooth because the spherical-inclusion denominator remains away from resonance for the adopted optical constants.

The partial derivatives can be obtained without numerical fitting. For $o=0$,
\begin{align}
\frac{\partial\epsilon_{\rm eff}}{\partial p}
&=\frac{3\epsilon_sL_w}{(1-S)^2},\\
\frac{\partial\epsilon_{\rm eff}}{\partial g}
&=\frac{3\epsilon_s(L_{\rm Au}-L_w)}{(1-S)^2},\\
\frac{\partial q}{\partial\epsilon_{\rm eff}}
&=\frac{9\epsilon_m^2}{(\epsilon_{\rm eff}+2\epsilon_m)^2}.
\label{eq:sensitivities}
\end{align}
Their products yield $\partial q/\partial p$ and $\partial q/\partial g$. At the worked point $(p,g)=(0.35,0.01)$,
\begin{equation}
\frac{\partial q}{\partial g}=6.67754+0.06395i.
\end{equation}
For example, a small absolute change $\delta g=0.001$ predicts $\delta\operatorname{Re}q\simeq0.00668$ at fixed size and pore capacity. The local linearization is accurate for sufficiently small changes and can be checked directly against the full expression.

This derivative gives a theoretical composition sensitivity, while an experimental detection limit additionally depends on noise and calibration. If $\sigma_s$ is the uncertainty of a corner-frequency slope and the other factors in Eq.~\eqref{eq:slope} are known, then a local uncertainty estimate is
\begin{equation}
\sigma_g\simeq\frac{\sigma_s}{|\partial s/\partial g|}.
\end{equation}
Particle-size dispersion, hydrodynamic uncertainty, and uncertainty in the optical constants add to this estimate. A numerical detection limit for the measured batch requires these inputs.

\subsection{Particle volume, mass loading, and calcination}

At fixed constituent fractions, $q$ is independent of the outer volume in the static approximation and $\alpha_0\propto D^3$. For an isolated impermeable sphere, $\gamma\propto D$, so at fixed focal geometry
\begin{equation}
\frac{f_c}{P_f}\propto D^2\operatorname{Re}q.
\label{eq:sizefc}
\end{equation}
For a permeable sphere, the right side is divided by $\chi(\beta)$. A 10\% diameter increase will give a factor 1.331 in static polarizability and a factor 1.21 in corner-frequency slope when the other factors remain fixed.

Mass and polarizability have a dependence on geometry and constituent fractions. The mass instantaneously contained within the outer volume of a fully wetted composite is 
\begin{equation}
m_{\rm contents}=V[(1-p)\rho_s+(p-g-o)\rho_w+g\rho_{\rm Au}+o\rho_o].
\end{equation}
This inventory includes exchangeable pore water. The effective inertial response depends separately on fluid entrainment, added mass and frequency-dependent hydrodynamic resistance. At a specified optical frequency, the electric-dipole response is determined by permittivity and volume, whereas the overdamped corner frequency depends on stiffness and drag. This distinction permits a consistent comparison of gravimetric and optical measurements.

If a dry specimen contains silica and gold, its gold mass fraction is
\begin{equation}
w_{\rm Au}=\frac{\rho_{\rm Au}g}
{\rho_s(1-p)+\rho_{\rm Au}g}.
\end{equation}
Therefore, a measured mass fraction converts to the volume fraction required in Eq.~\eqref{eq:mg} through
\begin{equation}
g=\frac{w_{\rm Au}\rho_s(1-p)}{\rho_{\rm Au}(1-w_{\rm Au})}.
\end{equation}
The density contrast and independently determined pore capacity both enter the conversion. Residual organic material adds another term to the dry mass balance.

Calcination illustrates why size and normalized polarizability should be treated together. Suppose a particle contracts by a diameter ratio $s=D_C/D_E$ while its silica volume remains constant. This illustrative conservation assumption gives
\begin{equation}
1-p_C=\frac{1-p_E}{s^3},\qquad
\frac{\alpha_C}{\alpha_E}=s^3\frac{q(p_C,0)}{q(p_E,0)}.
\label{eq:shrink}
\end{equation}
Taking $p_E=0.50$ and the reported approximate contraction $s=0.95$ gives $p_C=0.41682$. With the present optical constants, $\operatorname{Re}\alpha_C/\operatorname{Re}\alpha_E=0.9994$, while the corner-frequency-slope ratio is 1.0520 if the permeability factor and focal field remain equal. The denser framework gives rise to a larger $q$, but the smaller outer volume nearly compensates for that in $\alpha$. So a larger measured slope can arise partly from reduced drag.

This numerical example gives a conservation interpretation of contraction. Actual calcination also changes framework density, surface chemistry, pore connectivity and permeability (but once measured these can be included). The example shows that optical enhancement from shrinkage must be calculated with product $Vq$ plus hydrodynamic factor not normalized optical contrast alone.

\subsection{Residual organics and exchanged pore fluid}

For a small organic fraction replacing water at fixed $p$ and $g$,
\begin{equation}
\frac{\partial\epsilon_{\rm eff}}{\partial o}
=\frac{3\epsilon_s(L_o-L_w)}{(1-S)^2}.
\end{equation}
The direction and magnitude of the optical change follow from the organic optical constant and fraction. If the organic material has a higher real permittivity than water and weak loss this substitution generally increases the real response in the present dielectric regime; at the same time, a coating can change pore access and hydrodynamic resistance. The experimental ordering between extracted and calcined preparations must therefore be considered with both mechanisms.

The pore-liquid sensitivity follows from
\begin{equation}
\frac{\partial L_f}{\partial\epsilon_f}
=\frac{3\epsilon_s}{(\epsilon_f+2\epsilon_s)^2}.
\end{equation}
Combining this with Eqs.~\eqref{eq:mg} and \eqref{eq:sensitivities} gives the response to an internal-fluid refractive-index change. If the outside liquid changes too then derivative of q also contains explicit dependence on $\epsilon_m$. This applies to refractive index sensing and solvent exchange. Optical-trap studies in binary liquids show that the surrounding medium can change the measured potential~\cite{SurroundingMedia}; an internal-loading assay should control the external liquid or include its change in the forward model.

\subsection{Linear power dependence and extinction}

\begin{figure*}[!t]
\centering\includegraphics[width=0.88\textwidth]{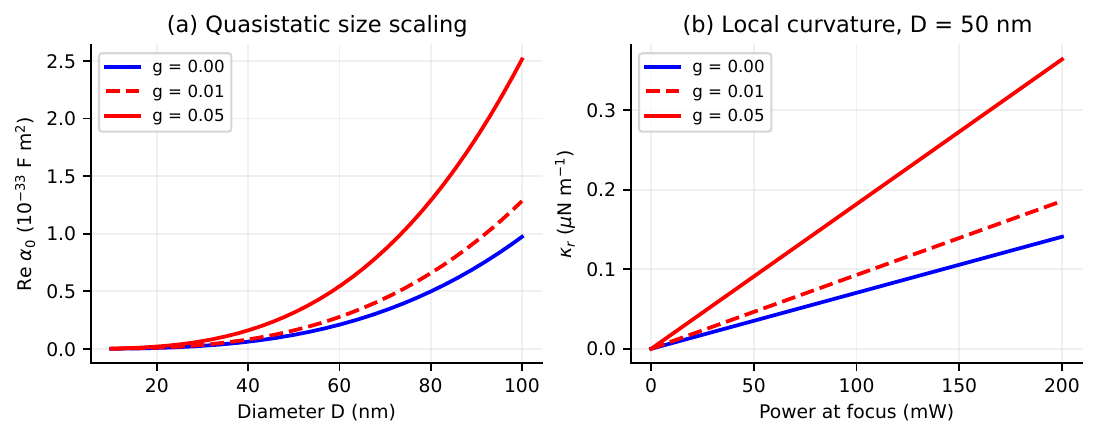}
\caption{Calculated size and field response. (a) Absolute quasistatic real polarizability for $p=0.35$ and three gold fractions. (b) Local conservative radial stiffness versus focal power for an illustrative 50-nm sphere and Gaussian radius $w_0=0.50$~$\mu$m. The curves describe local field curvature with linear material response; composition changes the slope. Thermal confinement is assessed separately in Sec.~\ref{sec:thermal}.}
\label{fig:sizepower}
\end{figure*}

Figure~\ref{fig:sizepower} illustrates an example of absolute polarizability and radial stiffness. The size panel is based on the quasistatic $D^3$ relation. The power panel has $D_0=50$~nm, $p=0.35$, and a Gaussian $\exp(-2)$ intensity radius of $w_0=0.50$ $\mu$m. These specified model parameters define an illustrative calculation; a quantitative comparison with the experiment requires the measured particle dimensions and calibrated focal field.

At $P_f=100$~mW, the conservative radial stiffness increases from 0.07042 to 0.18191~$\mu$N/m between the unloaded and 5\%-gold cases. Table~\ref{tab:force} gives the associated formal corner frequencies using isolated spherical Stokes drag, together with radiation-corrected dipole scattering and absorption cross sections. These relaxation frequencies describe local harmonic curvature. Interpreting them as measurable Lorentzian corner frequencies requires sufficiently localized motion and an appropriate drag and force model, as discussed in Sec.~\ref{sec:thermal}.

\begin{table}[tb]
\caption{Illustrative response at $p=0.35$, $D_0=50$~nm, $w_0=0.50$~$\mu$m, and $P_f=100$~mW. Stiffness is in $\mu$N/m, frequency in Hz, and cross sections in $10^{-18}$~m$^2$. Frequencies are local harmonic estimates using isolated Stokes drag; their thermal-confinement conditions are discussed in Sec.~\ref{sec:thermal}.}
\label{tab:force}
\centering\small
\begin{tabular}{crrrr}
\toprule
$g$ & $\kappa_r$ & $f_c$ & $C_{\rm sca}$ & $C_{\rm abs}$\\
\midrule
0.00 & 0.07042 & 23.735 & 0.01218 & 0.00000 \\
0.01 & 0.09285 & 31.295 & 0.02118 & 0.18695 \\
0.05 & 0.18191 & 61.316 & 0.08129 & 0.92390 \\
\bottomrule
\end{tabular}
\end{table}

The calculated stiffness curves are linear because the model uses fixed linear optical constants and a fixed focal geometry. Composition changes their slopes. Departures from linear power dependence in an experiment could arise from nonlinear polarization, heating, shifts in equilibrium position, detector response, or force anharmonicity. Distinguishing these mechanisms requires additional measurements and calibration, including temperature, position, and detector response.

The calculation of extinction also sheds some light on the real polarizability enhancement. In the lossless-material approximation, extinction is due to scattering only. In the presence of gold absorption becomes dominant and the calculated absorptive cross section is larger than the scattering cross section for the 50-nm particle. A better estimate of temperature would require modeling heat conduction in the particle, surrounding liquid and chamber walls as well as absorption by the liquid. 

\subsection{Thermal confinement and the meaning of local stiffness}
\label{sec:thermal}

A positive local restoring stiffness, $\kappa=-\partial F/\partial x>0$, is one condition for confinement along the corresponding coordinate. Thermal motion also samples the finite optical potential, while radiation pressure affects the axial equilibrium~\cite{Gieseler2021}. Integrating Eq.~\eqref{eq:force} for a position-independent scalar polarizability gives the conservative contribution
\begin{equation}
U(\mathbf r)=-\frac{\operatorname{Re}\alpha}{2n_mc\epsilon_0}I(\mathbf r),
\end{equation}
with zero assigned where the intensity vanishes. For the Gaussian example, the depth of this conservative contribution at the waist is
\begin{equation}
U_0=\frac{P_f\operatorname{Re}\alpha}{\pi n_mc\epsilon_0w_0^2}
=\frac{\kappa_r^{\rm grad}w_0^2}{4}.
\label{eq:depth}
\end{equation}
The quantity $U_0$ characterizes the gradient potential; an escape barrier for the complete trap requires the total force, including its nonconservative components.

A locally harmonic thermal distribution would have a one-coordinate width
\begin{equation}
\frac{\sigma_x}{w_0}=\sqrt{\frac{k_BT}{\kappa_r^{\rm grad}w_0^2}}
=\sqrt{\frac{k_BT}{4U_0}}.
\label{eq:thermalwidth}
\end{equation}
The harmonic expansion is self-consistent when this ratio is small, with analogous localization in the axial direction. This criterion concerns thermal exploration of the field, in addition to the electromagnetic small-size criterion.

For the 50-nm examples at 100~mW and 293~K, $U_0/k_BT$ is approximately 1.09, 1.43, and 2.81 for $g=0$, 0.01, and 0.05. The corresponding formal harmonic widths are $\sigma_x/w_0=0.479$, 0.417, and 0.298. These widths occupy appreciable fractions of the waist, so the local harmonic approximation is weak for this illustrative parameter set. Accordingly, Fig.~\ref{fig:sizepower}(b) and Table~\ref{tab:force} report local curvature and its formal relaxation scale; sustained thermal confinement requires a separate assessment of the force landscape and escape time.

At fixed composition, field, and temperature, the static potential depth scales as $D^3$. A diameter of 100~nm would therefore increase these conservative depths by a factor of eight, to approximately 8.70, 11.48, and 22.48~$k_BT$, while increasing the size parameter to $x=0.392$. The electric-dipole Mie comparison then changes the real static polarizability by approximately 2.6\%, 2.4\%, and 1.9\%, respectively. This comparison illustrates the competing requirements of sufficient confinement and electromagnetic model accuracy. Three-dimensional stability still requires a restoring total force about the actual equilibrium and a residence time adequate for the measurement. The trajectories belong to the measured particles and calibrated apparatus.

The direct multiphase, sequential, and Bruggeman formulations are compared for $p=0.35$, as illustrated in Figure~\ref{fig:geometry}(a). The branch-continuation analysis reveals a maximum discrepancy of approximately 6.4\% in the real normalized response between the Bruggeman formulation and the direct multiphase model across the interval $0\leq g\leq0.05$. This discrepancy reflects the differences between the effective-medium formulations under identical optical constants and constituent volume fractions. The suitability of each formulation for describing experimentally investigated particles is governed by their underlying microstructure.

The influence of constituent topology on the optical response is further examined in Figure~\ref{fig:geometry}(b), where a concentric configuration comprising a water core, an intermediate gold shell, and an external silica shell is compared with a dispersed-inclusion composite possessing identical total phase fractions. The layered configuration exhibits negative real polarizability across a substantial portion of the investigated parameter range, arising from coupled polarization modes established at the constituent interfaces. Negative real polarizability corresponds to a reversal of the local optical gradient force relative to the high-intensity trapping region. The representation of an ultrathin continuous metallic shell using bulk optical constants constitutes an idealized approximation, with a physically realistic description requiring consideration of surface-dependent and size-dependent effects. These results highlight the fundamental influence of constituent topology on the effective optical response and establish the importance of structural characterization when interpreting pronounced spectral or loading-dependent features associated with gold incorporation.

Figure~\ref{fig:validity}(a) illustrates the hydrodynamic resistance factor derived from Eq.~\eqref{eq:brinkman}. For a constant physical trap stiffness, the corresponding corner frequency increases by a factor of $1/\chi$. The validity of the quasistatic description is further examined through the ratio between the real electric-dipole Mie polarizability and its quasistatic counterpart for an effective homogeneous sphere, presented in Figure~\ref{fig:validity}(b). Departures from unity provide a quantitative measure of finite-size corrections to the electric-dipole contribution. For particles of larger dimensions, the complete optical force additionally incorporates higher-order multipolar contributions and the spatial characteristics of the focused incident electromagnetic field. The analysis therefore provides a quantitative assessment of the accuracy of the quasistatic approximation at the electric-dipole level.

\section{Discussion}

\subsection{Interpretation of the preparation-dependent response}

The reported stiffness ordering is qualitatively consistent with the enhancement of the optical response associated with gold incorporation. Within the specified effective-medium formulation at 1064~nm, the substitution of pore water by dilute gold inclusions increases the real component of the polarizability owing to the complex dielectric contrast between the constituent phases. The magnitude of this enhancement is governed by the gold loading fraction, overall particle volume, and geometrical arrangement of the metallic inclusions. Relating the predicted polarizability enhancement to experimentally measured corner frequencies further requires consideration of hydrodynamic drag and the spatial distribution of the focused optical field.

The distinction between calcined and solvent-extracted particles arises from the interplay of compositional, geometrical, and hydrodynamic effects. The removal of organic constituents modifies the relative phase fractions, structural contraction simultaneously alters the particle volume and silica volume fraction, while changes in pore connectivity can influence the hydrodynamic resistance experienced by the particle. For the particular case of contraction under conserved silica volume, the relationship established in Eq.~\eqref{eq:shrink} indicates that the absolute polarizability remains approximately constant, whereas the corner-frequency slope increases as a consequence of reduced hydrodynamic drag. A physically meaningful interpretation of the preparation-dependent stiffness ordering therefore requires complementary optical and hydrodynamic characterization of the particles.

\begin{strip}
\begin{minipage}{\textwidth}
\setlength{\abovecaptionskip}{10pt}
\centering\includegraphics[width=0.88\textwidth]{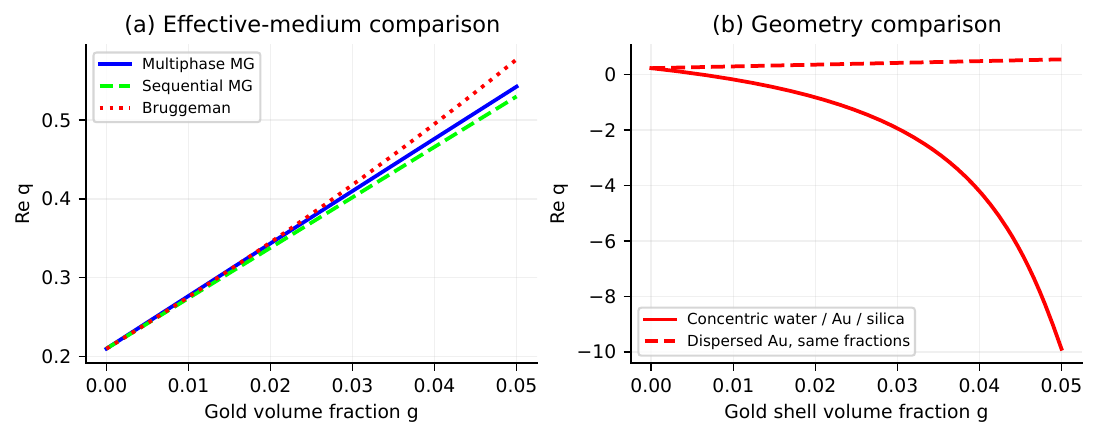}
\captionof{figure}{Structural dependence of the calculated polarizability. (a) Multiphase Maxwell--Garnett, volume-conserving sequential Maxwell--Garnett, and passive-branch Bruggeman predictions at $p=0.35$. (b) An explicit water-core/gold-shell/silica-shell geometry compared with dispersed gold at identical total phase fractions. The core occupies 0.30 of the outer volume; gold occupies $g$ and silica occupies $0.70-g$, so the dispersed comparison uses pore capacity $p=0.30+g$.}
\label{fig:geometry}
\end{minipage}
\end{strip}

Single-particle measurements separate the response of an individual particle from variation across a batch. Measuring the slope of its corner frequency against laser power, together with independent estimates of diameter, drag, and gold loading, would support a more constrained polarizability inference. Measurements on the same particle before and after controlled loading would further reduce uncertainty associated with differences between particles.

\subsection{Parameter identifiability and uncertainty}

A single slope of corner frequency against laser power provides one real observable. For a known focal field, Eq.~\eqref{eq:slope} constrains the combination $V\operatorname{Re}q/\gamma$. Different combinations of porosity, gold fraction, diameter, and permeability can produce the same slope. Additional independent observables are therefore needed to constrain these parameters separately.

Microscopy, for example, places constraints on outer dimensions, chemical analysis places constraints on loading and a driven-response calibration can place constraints on drag. Optical scattering or absorption can provide sensitivity to the imaginary component, and potentially geometry, as well. Dispersion and volume scaling remain coupled, but measurements at multiple wavelengths, alongside consistent force and detector models, can potentially separate them. Different observables are most useful when their parameter sensitivities differ.

Let $\boldsymbol\theta$ collect the unknown material and geometric parameters and $\mathbf y$ the independent measurements. The local sensitivity matrix is
\begin{equation}
J_{ij}=\frac{\partial y_i}{\partial\theta_j}.
\end{equation}
With measurement covariance $\Sigma$, an approximate information matrix is $J^{\mathsf T}\Sigma^{-1}J$. Its rank identifies combinations that the chosen measurements can constrain. This formulation explains why additional powers on the same linear curve mainly improve the precision of a slope, while additional physical observables can add independent parameter information.

For an absolute polarizability obtained from the Gaussian inversion, independent small uncertainties give
\begin{equation}
\left(\frac{\sigma_\alpha}{\alpha}\right)^2\simeq
\left(\frac{\sigma_b}{b}\right)^2+
16\left(\frac{\sigma_w}{w_0}\right)^2+
\left(\frac{\sigma_{\mathcal T}}{\mathcal T}\right)^2+
\left(\frac{\sigma_n}{n_m}\right)^2,
\label{eq:uncertainty}
\end{equation}
where $b=d\kappa_r/dP_{\rm obj}$ and its uncertainty contains the drag conversion. Correlated parameters require the full covariance propagation. The uncertainty in diameter enters as $3\sigma_D/D$ at first order, together with uncertainty in $q$. These relationships establish the principal calibration requirements for determining the achievable precision of the recovered material response.

\begin{figure*}[b]
\setlength{\abovecaptionskip}{10pt}
\centering\includegraphics[width=0.88\textwidth]{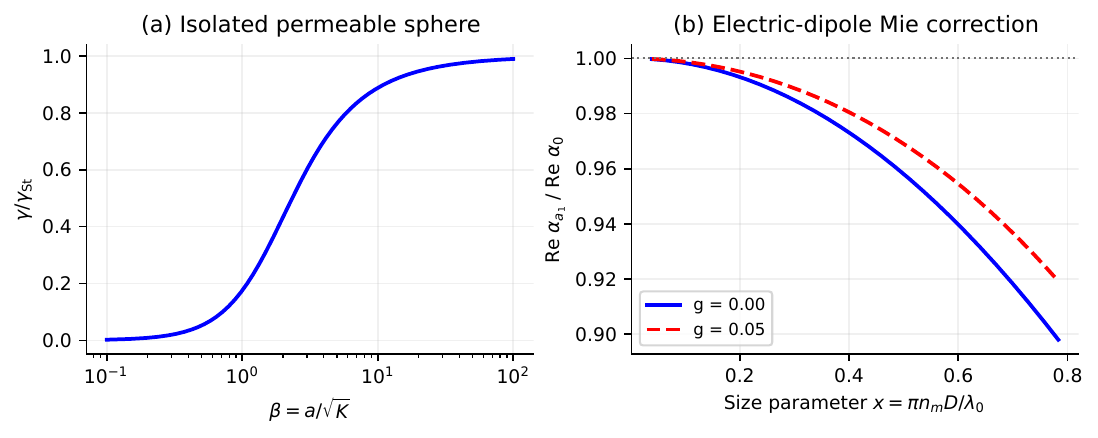}
\caption{Hydrodynamic and electromagnetic checks. (a) Drag relative to an impermeable sphere for the uniform Brinkman permeability model. (b) Real electric-dipole polarizability from the Mie coefficient relative to the quasistatic prediction for $p=0.35$, with zero and 5\% gold. Blue denotes the unloaded model and red the gold-loaded model in (b); the horizontal reference line marks equality.}
\label{fig:validity}
\end{figure*}

\subsection{Relation to earlier work and implications for sensing}

The reduction in optical contrast associated with water-filled pores accords with the physical interpretation established in earlier optical trapping experiments involving controlled-pore glass~\cite{Wang12}, despite differences in particle dimensions and trapping geometries. The calculations generalize this interpretation within a volume-conserving silica--water--gold composite framework, establishing a theoretical connection between the effective optical response, structural modifications induced by calcination and solvent extraction, and the incorporation of gold inclusions.

Recent work shows that surface modification can alter the motility of mesoporous silica in random optical fields~\cite{Sadri2026}. A focused optical trap operating at the single-particle level provides a complementary approach to characterization through frequency-domain measurements of particle dynamics. Variations associated with different preparation conditions can be experimentally resolved even when the individual microscopic contributions remain to be fully established. The forward modelling framework developed here specifies the optical and hydrodynamic parameters required to translate these observed differences into a quantitative physical interpretation.

A potential application to internal-loading assessment involves comparative measurements of an individual particle before and after controlled exchange of its pore contents, accompanied by monitoring of its dimensions and position within the focal region. Variations in the corner-frequency slope may originate from changes in optical loading, hydrodynamic resistance, or the properties of the surrounding medium. The corrections associated with drag and the focal-field distribution are incorporated through Eq.~\eqref{eq:ratio}, whereas the compositional dependence of the effective optical response is quantified by the sensitivity relations in Eq.~\eqref{eq:sensitivities}. Establishing the applicability of this approach to chemical detection would further require identification of a specific analyte, appropriate selectivity controls, systematic concentration-dependent measurements, and determination of a detection limit from experimentally characterized noise.

Further insight into the internal structure of the particles could be obtained through polarization-resolved measurements sensitive to optical anisotropy, complemented by spectroscopic characterization capable of differentiating absorptive and scattering contributions. Following appropriate calibration of optical forces and constituent composition, contemporary optical-manipulation techniques~\cite{Volpe2023} offer additional possibilities for extending the experimental framework. Within the scope of the present investigation, the principal finding remains the systematic dependence of particle dynamics on preparation conditions, supported by a quantitative theoretical framework for distinguishing the respective contributions of optical polarizability and hydrodynamic resistance.

\section{Conclusion}

Optical trapping of calcined, solvent-extracted, and gold-loaded AMS-6 particles gave corner frequencies that increased with laser power. The experimentally derived stiffness estimates, obtained within the framework of spherical Stokes drag, establish a preparation-dependent ordering in which gold-loaded particles exhibit the greatest trapping stiffness, followed by calcined and solvent-extracted particles. The variability observed among individual-particle response curves further emphasizes the importance of single-particle measurements as a complement to conventional ensemble-based characterization, particularly when investigating structurally and compositionally heterogeneous materials.

The volume-conserving effective-medium formulation developed in this study provides a quantitative relationship between the constituent fractions of silica, pore water, residual organic material, and gold and the resulting complex optical polarizability. At 1064~nm, the illustrative calculations for $p=0.35$ yield $\operatorname{Re}q=0.20994$, 0.27682, and 0.54236 for gold fractions of 0, 0.01, and 0.05, respectively. The corresponding absolute polarizabilities in SI units are determined through specification of the external particle volume. The analytical sensitivity relations, comparative effective-medium formulations, concentric-layer calculations, and electric-dipole Mie analysis collectively establish the dependence of the predicted optical response on constituent composition, structural geometry, and the underlying electromagnetic approximations.

The relationship between optical polarizability and experimentally accessible corner frequencies is governed by the combined influence of focal-field curvature and hydrodynamic resistance. The representative contraction analysis demonstrates that preparation-induced variations in corner frequency may originate from changes in hydrodynamic drag, even under conditions where the absolute quasistatic polarizability remains approximately constant. Gold incorporation, in turn, produces a calculated enhancement of the optical polarizability accompanied by absorptive contributions arising from the metallic constituent. For the illustrative 50-nm particle, the relatively shallow optical potential compared with the characteristic thermal-energy scale establishes the need for an independent assessment of confinement stability before local trapping stiffness can be associated with sustained optical confinement. Quantitative recovery of optical polarizability from experimentally measured power-dependent responses therefore requires particle-specific characterization of size, composition, hydrodynamic resistance, and focal-field properties, together with an electromagnetic description appropriate to the relevant particle-size regime.

\appendix
\section{Spectral normalization and sampled relaxation}
\label{app:psd}

Fourier transformation of Eq.~\eqref{eq:langevin} gives $\widetilde x(\omega)=\widetilde\xi(\omega)/(\kappa-i\omega\gamma)$ under the stated convention. Dividing the white-force spectrum by the squared modulus of the denominator and expressing frequency in cycles per second yields Eq.~\eqref{eq:psd}. The associated time correlation is
\begin{equation}
C_x(t)=\frac{k_BT}{\kappa}\exp(-2\pi f_c|t|).
\end{equation}
This relation provides a second representation of the same relaxation rate and clarifies the distinction between the corner frequency and the sampling frequency.

For ideal point sampling at interval $\Delta t=1/f_s$, define $r=\exp(-2\pi f_c\Delta t)$ and $\sigma_x^2=k_BT/\kappa$. Summing the discrete correlation sequence gives the one-sided aliased spectrum over $0<f<f_s/2$:
\begin{equation}
S_x^{\rm samp}(f)=\frac{2\sigma_x^2}{f_s}
\frac{1-r^2}{1+r^2-2r\cos(2\pi f/f_s)}.
\label{eq:sampled}
\end{equation}
Actual data require that the associated detector transfer function and the acquisition filter be included. Equation~\eqref{eq:sampled} represents the ideal sampled Ornstein-Uhlenbeck process and is obtained from the exponential correlation. It reduces to the Lorentzian in the continuous limit and approaches it at frequencies small compared to $f_s$ when $f_c\ll f_s$.

In the case of the reported 40 kHz acquisition frequency and corner frequencies of the order of tens of Hz, the mechanical roll-off is well below Nyquist. The choice of fit interval still makes a difference, because detector noise, filtering, drift and finite record length affect different frequencies. Methods for treating these effects and estimating uncertainty in fitted parameters are described in the spectral calibration literature~\cite{BergSorensen2004}. The associated calculations keep the experimentally determined corner frequencies and use them only to perform the checks described in the main text.

\section{Explicit coated-sphere polarizability}
\label{app:layers}

For a core radius $a$, outer radius $b$, and $t=(a/b)^3$, the dipole polarizability of a core with $\epsilon_c$ and shell with $\epsilon_l$ in medium $\epsilon_m$ is
\begin{equation}
\alpha_{\rm cs}=4\pi\epsilon_0\epsilon_m b^3\frac{N}{D_c},
\end{equation}
where
\begin{align}
N={}&(\epsilon_l-\epsilon_m)(\epsilon_c+2\epsilon_l)
+t(\epsilon_c-\epsilon_l)(\epsilon_m+2\epsilon_l),\\
D_c={}&(\epsilon_l+2\epsilon_m)(\epsilon_c+2\epsilon_l)
+2t(\epsilon_l-\epsilon_m)(\epsilon_c-\epsilon_l).
\end{align}
The coefficients follow from continuity of the potential and normal displacement field at both interfaces. The limit $t\to0$ gives a homogeneous sphere with the shell permittivity, while $t\to1$ gives a homogeneous sphere with the core permittivity. If core and shell permittivities are equal, the result is a homogeneous sphere for every value of $t$. These limits were used as numerical consistency checks.

In the case of the three-layer system, the water core fraction is 0.30 and the water plus gold fraction is $0.30+g$. The first recurrence relation takes $t_1 = 0.30 / (0.30+g)$. This provides an effective permittivity of the water core with a gold shell. In the second recurrence relation, we have $t_2 = 0.30+g$ and embed the water-gold object in silica. Both cases plotted in Fig.~\ref{fig:geometry} (b) have the same water, gold and silica volumes. Thus the effect of the geometry of the system is being studied.

\section{Mie dipole convention and numerical checks}
\label{app:mie}

Let $m_r=\sqrt{\epsilon_{\rm eff}/\epsilon_m}$, $x=k_ma$, $\psi_1(z)=zj_1(z)$, and $\xi_1(z)=zh_1^{(1)}(z)$. The electric-dipole coefficient is
\begin{equation}
a_1=\frac{m_r\psi_1(m_rx)\psi_1'(x)-\psi_1(x)\psi_1'(m_rx)}
{m_r\psi_1(m_rx)\xi_1'(x)-\xi_1(x)\psi_1'(m_rx)}.
\end{equation}
For the $\exp(-i\omega t)$ convention and outgoing Hankel function, its small-size form is
\begin{equation}
a_1\sim-\frac{2i}{3}
\frac{\epsilon_{\rm eff}-\epsilon_m}{\epsilon_{\rm eff}+2\epsilon_m}x^3.
\end{equation}
Equation~\eqref{eq:mie} allows us to check the sign and the normalization of the dynamic comparison. We follow a passive effective medium continuously in the square-root branch.

The Mie calculation evaluates spherical Bessel functions and their derivatives and checks the small-size limit. The radiation-corrected dipole calculation is separately checked for non-negative absorption in the passive cases considered. Geometry and composition plots use quasistatic polarizabilities, while the Mie calculation tests finite-size effects. This distinction makes the approximation associated with each plotted quantity explicit.

\section*{Author contributions}
Iftekher S. Chowdhury performed the experimental work. Eric Howard was responsible for the theoretical work, computational modelling, numerical simulations, and analysis of the results. Shah Haque contributed to the computational and numerical work.

\section*{Acknowledgments}
The authors gratefully acknowledge Alfonso E. Garcia-Bennett of Macquarie University for providing the mesoporous silica nanoparticles used in the experiments. The authors thank Xavier Vidal for his contributions to the original study. The optical-trapping experiments were performed in the Diamond Nanoscience Laboratory at Macquarie University, Sydney, Australia.

\section*{Funding}
This research did not receive any specific grant from funding agencies in the public, commercial, or not-for-profit sectors.

\section*{Declaration of competing interests}
The authors declare that they have no known competing financial interests or personal relationships that could have appeared to influence the work reported in this paper.

\section*{Data availability}
The model equations, optical constants, calculation inputs, and representative numerical results are reported in this article. The experimental results analyzed here are presented in Figs.~\ref{C_cf_range}--\ref{AverageValue}.

\section*{Declaration of generative AI and AI-assisted technologies in the manuscript preparation process}
During the preparation of this work, the authors used ChatGPT (OpenAI) exclusively for journal formatting and typesetting adjustments. The tool was not used for literature review, data analysis, numerical or theoretical modeling, or the generation of scientific results. After using this tool, the authors reviewed and edited the content as needed and take full responsibility for the content and final integrity of the publication.

\begingroup
\small
\setlength{\bibsep}{2pt}

\endgroup
\end{document}